\documentclass[conference]{IEEEtran}
\IEEEoverridecommandlockouts

\usepackage{cite}
\usepackage{amsmath,amssymb,amsfonts}
\usepackage{algorithmic}
\usepackage{graphicx}

\usepackage{textcomp}
\usepackage{xcolor}
\usepackage{float}
\usepackage[caption=false,font=footnotesize]{subfig}
\usepackage{tikz}
\usepackage[american]{circuitikz}
\usepackage{circuitikz}
\usetikzlibrary{arrows.meta,calc,positioning}

\usepackage{hyperref}
\hypersetup{
    colorlinks=true,
    linkcolor=black,
    urlcolor=black,
    citecolor=black
}

\def\BibTeX{{\rm B\kern-.05em{\sc i\kern-.025em b}\kern-.08em
     T\kern-.1667em\lower.7ex\hbox{E}\kern-.125emX}}
\begin{document}

\title{Decentralized Software-based EMT Stability Enhancement for Power-electronics-rich Microgrids
\thanks{This work was partly supported by the U.S. National Science Foundation (NSF) Grants ECCS-2328205 and ECCS-2540300.}}
\author{\IEEEauthorblockN{Yuan Liu,\,Imasha Balahewa,\,and Tong Huang}
\IEEEauthorblockA{\textit{Department of Electrical and Computer Engineering} \\
\textit{San Diego State University}\\
San Diego, USA \\
Email: \texttt{\{yliu4065,\,ibalahewa4996,\,thuang7\}@sdsu.edu}}}
\maketitle

\begin{abstract}
This paper presents a module deployed at inverter-based resources (IBRs) to enhance the stability of its host microgrid at the electromagnetic transient (EMT) timescale without communication. Such a module is termed the Stability Enhancement Module (SEM).
The proposed SEM is a separate software module that complements existing IBR controllers. It enhances the system-level stability by passivating IBR closed-loop dynamics seen by its host microgrid. This module uses the local IBR state-space model and requires no communication among the IBRs in the microgrid, information about the microgrid network dynamics, or additional power electronic hardware.
The effectiveness of the proposed approach is tested in two networked microgrids. Simulations show that instability may occur when two stable microgrids are interconnected. The results further show that the proposed SEM can effectively stabilize the two networked microgrids without communication or additional hardware. The proposed SEM provides a practically feasible solution for IBR manufacturers who concern about the system-level performance of their IBRs.

\end{abstract}


\section{Introduction}

Microgrids are an essential building block of future distribution systems, as they simplify the integration of massive distributed energy resources (DERs), such as solar, wind, and battery storage, while improving system resilience and sustainability \cite{Huang_SEI,9559389}. In an islanded microgrid, multiple IBRs operate together to regulate the voltage and frequency under different operating conditions. The microgrid's dynamic behavior depends on both network characteristics and interactions among internal control and filtering dynamics of interconnected IBRs. Therefore, an IBR that is stable in islanded operation may exhibit undesirable behavior when integrated into its host grid. Several such real-world events have been reported in the literature. In the Electric Reliability Council of Texas (ERCOT) event of 2009, a faulted transmission line and subsequent outage in the network caused a large doubly fed induction generator-based wind farm to be radially connected to a series compensator network, resulting in growing subsynchronous control interactions that damaged both the series capacitor and wind turbine \cite{CI_ERCOT_wind}. Reference \cite{CI_HVDC} presents many control interaction-related events in voltage source converter HVDC systems caused by changes in converter operating conditions and network configurations. The North American Electric Reliability Corporation (NERC) report provides three events in hybrid battery energy storage systems and solar photovoltaic systems involving controller integration challenges that led to IBR disconnection \cite{CI_NERC}. Similar events may also appear in low-inertia, renewable-rich IBR-dominated microgrids \cite{conv_driven_stability, MG_stability}.

There are many approaches in the literature for addressing events caused by converter-induced instability, converter-control interactions, or converter-network interactions. These approaches fall into centralized system-level analysis, impedance-based analysis, and passivity-based analysis \cite{conv_driven_stability}. Centralized system-level approaches use detailed dynamic models for time-domain simulations or eigenvalue analysis to assess stability \cite{timedomain_SA, impedance&eigval_SA}. Impedance-based approaches use terminal impedance/admittance representations to assess converter-network interactions and stability. They also support virtual impedance design, active damping placement, and droop gain tuning \cite{impedance_based, impedance_based1, impedance_based2}. Passivity-based approaches use local input-output passivity or dissipativity conditions to assess the system stability and design decentralized controllers \cite{passivity_MG, passivity_compsite,passivity_VSO}. Passivity-based stability enhancement can be achieved by modifying the original IBR controller or by introducing an external interface to passivate the system. A non-intrusive passivity-based stability enforcement interface avoids reprogramming the IBR controller but requires an external power-electronic interface \cite{Huang_SEI}. For IBR manufacturers who can access or reprogram IBR controllers, it is more desirable to enhance system-level stability with an additional software module embedded in their IBRs than to add new hardware.   

Building on the IBR manufacturers' perspective, this paper proposes a software-based module, i.e., SEM, to enhance microgrid stability at the EMT timescale. The proposed SEM is designed using the IBR state-space model and incorporated into the existing control architecture without fully replacing the original IBR controller. The proposed controller modifies selected internal states associated with the IBR's closed-loop dynamics. The Kalman-Yakubovich-Popov (KYP) lemma is used to determine the SEM parameters needed to enforce the required passivity conditions. This decentralized, software-based stability enhancement approach uses only the local IBR state-space model and requires no communication with other IBRs or knowledge of the network dynamics. Its effectiveness is evaluated in two networked microgrids. 

The rest of the paper is structured as follows. Section \ref{sec:prob} introduces the IBR model and establishes the passivity requirement for stability enhancement. Section \ref{sec:method} describes the proposed stability enhancement module design in detail. Section \ref{sec:case_study} presents the simulation results evaluating the proposed approach in two networked microgrids. Section \ref{sec:concl} concludes the paper and outlines the future work.

\section{Stability Enhancement by Passivation}
\label{sec:prob}

This section presents the closed-loop dynamics of a grid-forming (GFM) IBR, and we formulate the stability enhancement problem as a problem of passivating the IBR.

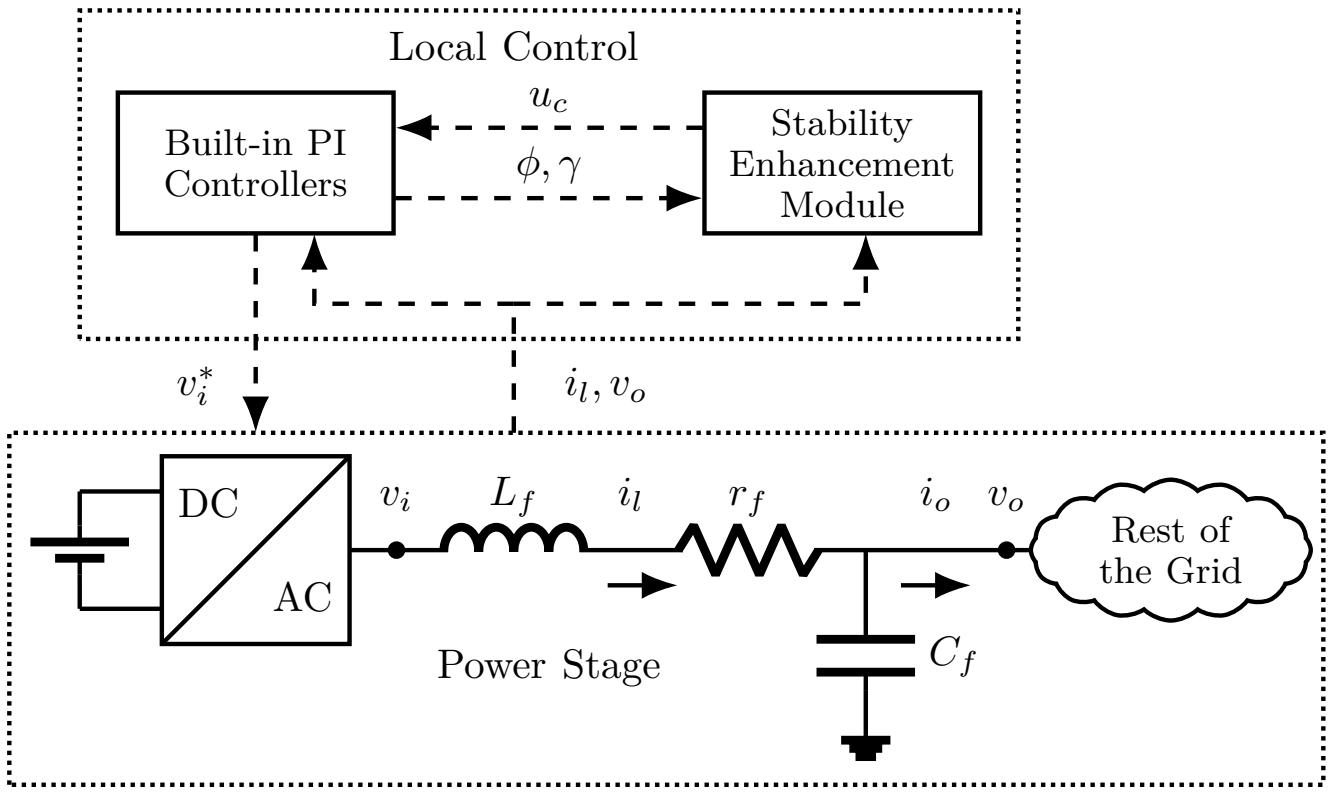
\begin{figure}[htbp]
\centering
\resizebox{\columnwidth}{!}{
\begin{circuitikz}[scale=0.75, transform shape, >=Latex, thick,
    block/.style={draw, rectangle, align=center, minimum height=1.05cm, minimum width=2.35cm, font=\small}
]
\usetikzlibrary{shapes.symbols}

\draw[densely dotted, line width=0.8pt] (-2.1, -2.0) rectangle (+9.1, +1.0);
\node at (2.5, -1.0) {Power Stage};

\draw (-0.8, -0.8) rectangle (+0.8, +0.8);
\draw (-0.8, -0.8) -- (+0.8, +0.8);
\node at (-0.4, +0.4) {DC};
\node at (+0.4, -0.4) {AC};
\draw (-1.5, +0.5) to[battery1] (-1.5, -0.5);
\draw (-1.5, +0.5) -- (-0.8, +0.5);
\draw (-1.5, -0.5) -- (-0.8, -0.5);

\draw (0.8, 0) -- (1.6, 0) to[L, l=$L_f$] (2.8, 0.0) -- (3.6, 0) to[R, l=$r_f$] (4.8, 0) -- (6.8, 0);
\draw (5.2, 0) -- (5.2, -0.6) to[C, l=$C_f$] (5.2,-1.2) node[ground]{};

\draw (1.2, 0) node[circ]{};
\node[above] at (1.2, 0.2) {$v_i$};
\draw [->] (3.0, -0.3) -- (3.6, -0.3);
\node[above] at (3.2, 0.2) {$i_l$};
\draw (6.4, 0) node[circ]{};
\node[above] at (6.4, 0.2) {$v_o$};
\draw [->] (5.5, -0.3) -- (6.1, -0.3);
\node[above] at (5.8, 0.2) {$i_o$};


\node[
    cloud,
    draw=black,
    fill=white,
    thick,
    cloud puffs=16,
    cloud puff arc=90,
    aspect=2.3,
    align=center,
    minimum width=1.2cm,
    minimum height=1.2cm,
    inner sep=2pt,
    font=\small
] (external) at (7.8,0)
    {Rest of\\the Grid};

\draw[densely dotted, line width=0.8pt] (-1.5, 1.8) rectangle (+6.5, +4.6);
\node at (2.2,  4.3) {Local Control};

\node[block, minimum height=1.2cm] (pi) at (0, 3.3) {Built-in PI\\Controllers};
\node[block, minimum height=1.2cm] (uc) at (5, 3.3) {Stability\\Enhancement\\Module};

\draw[->, dashed] ([yshift=0.30cm]uc.west) -- node[above]{$u_c$} ([yshift=0.30cm]pi.east);
\draw[->, dashed] ([yshift=-0.30cm]pi.east) -- node[above]{$\phi,\gamma$} ([yshift=-0.30cm]uc.west);
\draw[->, dashed] (pi.south) -- (0, 1.0);
\node[left] at (-0.2, 1.4) {$v_i^*$};
\draw[dashed](2.2, 1.0)--(2.2, 2.1);
\draw[->, dashed](2.2, 2.1)--(0.5, 2.1)--(0.5, 2.7);
\draw[->, dashed](2.2, 2.1)--(5.2, 2.1)--(5.2, 2.7);
\node[right] at (2.5, 1.4) {$i_{l},v_{o}$};

\end{circuitikz}}
\caption{Architecture of the proposed stability enhancement module incorporated with an existing IBR controller.}
\label{fig200}
\end{figure}

\subsection{IBR Dynamics}

A GFM IBR consists of power-sharing, voltage, and current controllers, together with an output filter as shown in Fig.~\ref{fig200}. The power-sharing controller regulates voltage magnitude and frequency through droop control, while inner voltage and current controllers provide fast regulation of the inverter output.

\subsubsection{RLC filter dynamics}
An inverter, initially modeled as a controllable voltage source $v_i$, connects to the external microgrid through an RLC filter consisting of a series inductance $L_f$, resistance $r_f$, and shunt capacitance $C_f$. The inverter regulates the voltage supply $v_o$, while the external network, including its loads, determines the current demand $i_o$.
Applying Kirchhoff's laws in the $dq$ reference frame yields the filter-inductor dynamics
\begin{equation}
L_f\dot i_l
=v_i-v_o-(r_fI_2+L_f\omega J)i_l,
\label{eq:filter_inductor}
\end{equation}
and the filter-capacitor dynamics
\begin{equation}
C_f\dot v_o
=i_l-i_o-C_f\omega Jv_o,
\label{eq:filter_capacitor}
\end{equation}
where $i_l=[i_{ld},i_{lq}]^\mathsf{T}$,
$v_i=[v_{id},v_{iq}]^\mathsf{T}$,
$v_o=[v_{od},v_{oq}]^\mathsf{T}$,
$i_o=[i_{od},i_{oq}]^\mathsf{T}$, $I_j$ is a $j$-by-$j$ identity matrix, and
\begin{equation*}
J=\begin{bmatrix}
0 & -1\\
1 & 0
\end{bmatrix}.
\label{eq:rotation_matrix}
\end{equation*}
The reference-frame angular frequency $\omega$ is assumed to remain close to its nominal value $\omega_n$.

\subsubsection{Current Controller Dynamics}

The RLC filter model treats the inverter as a controllable voltage source $v_i$. Inside the inverter, $v_i$ is generated by a proportional-integral (PI) controller that tracking the inductor-current reference $i_l^*$.
Assuming sufficiently fast inverter switching and operation within its voltage limits, $v_i=v_i^*$.
Let $\gamma$ denote the current-controller integral states. The controller equations are
\begin{equation}
\begin{aligned}
\dot{\gamma} &= i_l^*-i_l,\\
v_i=v_i^* &= K_{pc}(i_l^*-i_l)
+K_{ic}\gamma
+L_f\omega_n Ji_l,
\end{aligned}
\label{eq:current_controller}
\end{equation}
where $K_{pc}$ and $K_{ic}$ are proportional and integral gains. The feedforward term $L_f\omega_n Ji_l$ approximates and cancels the rotating term $L_f\omega Ji_l$ in \eqref{eq:filter_inductor}.

\subsubsection{Voltage Controller Dynamics}

The inductor-current reference $i_l^*$ is
generated by an outer PI controller regulating
the filter-capacitor voltage $v_o$.
Let $\phi$ denote its integral states and
$v_o^*$ the reference output voltage.
The controller equations are
\begin{equation}
\begin{aligned}
\dot{\phi} &= v_o^*-v_o,\\
i_l^* &= K_{pv}(v_o^*-v_o)
+K_{iv}\phi
+Fi_o+C_f\omega_n Jv_o,
\end{aligned}
\label{eq:voltage_controller}
\end{equation}
where $K_{pv}$ and $K_{iv}$ are proportional and integral gains.
Similarly, $C_f\omega_n Jv_o$ approximates and cancels the rotating term in \eqref{eq:filter_capacitor}.

\subsubsection{Reduced IBR Dynamics} 

This paper considers the IBR's dynamics at the EMT timescale. At such a timescale, the states in the power controller, i.e., the droop controller that outputs $v_o^*$ in \eqref{eq:voltage_controller} and the low pass filter for real and reactive power, change slowly and are nearly constant \cite{Huang_SEI}, compared with fast states $x_F=\begin{bmatrix}\phi^{\mathsf T} & \gamma^{\mathsf T} & i_{l}^{\mathsf T} & v_{o}^{\mathsf T}\end{bmatrix}^{\mathsf T}$. Using this time scale separation approximation, the IBR dynamics can be represented by
\begin{equation}
    \dot x_F=A_F x_F+B_F u
    \label{eq:fast_affine_model}
 \end{equation}
where matrices $A_F$ and $B_F$ can be collected from \eqref{eq:filter_inductor}, \eqref{eq:filter_capacitor}, \eqref{eq:current_controller}, and \eqref{eq:voltage_controller}; and $u=-i_o$. Defining the deviation variables $\Delta x=x_F-x_E$ and $\Delta u=u-u_E$ where $x_E$ and $u_E$ are the steady-state $x_F$ and $u$, and subtracting from \eqref{eq:fast_affine_model}
yields a linear system
\begin{equation}
    \Delta\dot{x}
        =A_F\Delta x+B_F\Delta u,\quad
    \Delta y=C_F\Delta x
\label{eq:fast_deviation_model}
\end{equation}
where
\begin{equation}
    C_F =
    \begin{bmatrix}
        0_{2\times2}&0_{2\times2}&0_{2\times2}&I_2
    \end{bmatrix}, \qquad \Delta y=\Delta v_o.
\end{equation}

\subsection{Normalization and New Actuation Signals}

The system $(A_F, B_F, C_F)$ is ill-conditioned because each component of $\Delta x$ has a different scale, and it is necessary to improve the numerical condition for subsequent controller design. The fast-state deviations are normalized through an invertible diagonal matrix $T\in\mathbb{R}^{8\times8}$ and define
\begin{equation}
    \Delta x=Tz,
    \label{eq:state_normalization}
\end{equation}
where $z\in\mathbb{R}^8$ denotes the normalized state
vector.
Substituting \eqref{eq:state_normalization} into \eqref{eq:fast_deviation_model} yields the system $(A, B, C)$:
\begin{equation}
    \dot z = Az+B\Delta u,\quad
    \Delta y = Cz,
\label{eq:normalized_model}
\end{equation}
where $A=T^{-1}A_FT,\quad 
    B=T^{-1}B_F,\quad
    C=C_FT$.

The scaling matrix $T$ is chosen as
\begin{equation}
T=\operatorname{diag}(s_\phi I_2,\, s_\gamma I_2,\,s_{i_l} I_2,\,s_{v_o} I_2),
\end{equation}
where, for example,
$s_\phi=\max\{\|\Delta\phi_d\|_\infty, \|\Delta\phi_q\|_\infty\}$,
and the other scales are defined similarly.
Scalars $s_\phi$, $s_{\gamma}$, $s_{i_l}$, and $s_{v_o}$ are obtained by performing a simulation of a single IBR powering a three-phase resistive load.

As illustrated in Fig.~\ref{fig200}, the SEM reshapes the IBR dynamics by introducing new actuation signals $u_c$ which enters the normalized
system through matrix $B_c$, i.e.,
\begin{equation}
    \dot z = Az+B\Delta u + B_c u_c
\end{equation}
where $u_c\in\mathbb{R}^6$, and
\begin{equation}
    B_c=
    T^{-1}\begin{bmatrix}
        I_2 & 0_{2\times2} &0_{2\times2}\\
        0_{2\times2} & I_2 & 0_{2\times2}\\
        0_{2\times2} & 0_{2\times2} & L_f^{-1}I_2\\
        0_{2\times2} & 0_{2\times2} & 0_{2\times2}
    \end{bmatrix}.
\label{eq:controller_injection}
\end{equation}
The first two block rows of $B_{c}$ modify the current and voltage controller integrator dynamics,
while the third block row modifies the dynamics $\dot{i_l}$ through the inverter voltage command $v_i^*$.
The fourth block row is zero because the dynamics $\dot{v_o}$ do not have direct algebraic dependencies on $u_c$. It is worth noting that no hardware is needed to introduce the new actuation signals $u_c$, as $\gamma$, $\phi$, and $v_i^*$ are digital signals. Accordingly, with $u_c$, the IBR dynamics before scaling becomes
$\Delta\dot{x}=A_F\Delta x+B_F\Delta u + TB_c u_c$.

The control law in the SEM is 
\begin{equation}
    u_c=K_z z+K_u\Delta u
    \label{eq:supplementary_law}
\end{equation}
where
$K_z\in\mathbb{R}^{6\times8}$, and
$K_u\in\mathbb{R}^{6\times2}$. The closed-loop system $(A_\mathrm{cl}, B_\mathrm{cl}, C)$ is
\begin{equation}
    \dot z = A_{\mathrm{cl}}z +B_{\mathrm{cl}}\Delta u,\quad
    \Delta y = Cz,
\label{eq:closed_loop_system}
\end{equation}
where 
\begin{equation}
    A_{\mathrm{cl}}=A+B_cK_z,\quad
    B_{\mathrm{cl}}=B+B_cK_u.
\label{eq:closed_loop_matrices}
\end{equation}

The SEM changes the system dynamics solely by digital actuation signals without modifying the physical power stage. It introduces decision variables $K_z$ and $K_u$, and the control objective of the SEM is \emph{how to make $(A_\mathrm{cl}, B_\mathrm{cl}, C)$ passive with respect to $(\Delta u, \Delta y)$ while minimizing steady-state errors on $\Delta y$, by changing digital signals $u_c$}. If each generation resource is equipped with the SEM and loads are modeled by impedance, system-level stability can be achieved, as the microgrid network itself is passive \cite{Huang_SEI}. In practice, it is often infeasible to equip each resource with the SEM. However, Section \ref{sec:case_study} will show that even partial deployment of the SEM still can stabilize an otherwise unstable microgrid.

\section{ Stability Enhancement Module}
\label{sec:method}

This section aims to passivate the dynamics \eqref{eq:closed_loop_system} while minimizing the steady-state error on the terminal voltage $v_o$, through the proposed SEM. As illustrated in Fig.~\ref{fig200}, the SEM generates control signals based on locally available controller states ($\phi$, $\gamma$) and measurements ($i_{l}$, $v_{o}$).

\subsection{Passivity Requirements}

The SEM is designed to make
the closed-loop inverter passive with respect to the port variables $(\Delta u,\Delta y)$.
Consider the quadratic storage function
\begin{equation}
    V(z)=\frac{1}{2}z^\mathsf{T}Pz,
    \qquad P=P^\mathsf{T}\succ0.
    \label{eq:storage_function}
\end{equation}
By taking the time derivative of \eqref{eq:storage_function} and using \eqref{eq:closed_loop_system},
\begin{equation}
    \dot V=\frac{1}{2}z^\mathsf{T}(PA_{\mathrm{cl}} + A_{\mathrm{cl}}^\mathsf{T}P)z+z^\mathsf{T}PB_{\mathrm{cl}}\Delta u.
\label{eq:storage_derivative}
\end{equation}
Since $\Delta y=Cz$, sufficient KYP conditions
for passivity with strictly negative-definite
state dissipation are
\begin{equation}
\begin{aligned}
    PA_{\mathrm{cl}}+A_{\mathrm{cl}}^\mathsf{T}P&\prec 0,\\
    PB_{\mathrm{cl}}&=C^\mathsf{T}.
\end{aligned}
\label{eq:kyp_conditions}
\end{equation}
These conditions guarantee the passivity condition
$\dot V\leq\Delta u^\mathsf{T}\Delta y$.

\subsection{Selecting $K_x$ and $K_u$}

To satisfy the KYP conditions in \eqref{eq:kyp_conditions} while improving steady-state performance, the following two-stage method is used for selecting $K_x$ and $K_u$.

\subsubsection{Stage 1} Substituting \eqref{eq:closed_loop_matrices} into \eqref{eq:kyp_conditions} introduces bilinear products between the storage matrix $P$ and controller gains $K_z$ and $K_u$ as in
\begin{equation}
\begin{aligned}
    P(A+B_cK_z)+(A+B_cK_z)^\mathsf{T}P&\prec 0,\\
    P(B+B_cK_u)&=C^\mathsf{T}.
\end{aligned}
\label{eq:kyp_bilinear}
\end{equation}
Define
\begin{equation}
    Q=P^{-1},\qquad L=K_zQ.
    \label{eq:kyp_substitution}
\end{equation}
Taking the congruent transformation, i.e., multiplying by $Q^{\mathsf{T}}=Q$ on the left and multiplying by $Q$ on the right of \eqref{eq:kyp_bilinear} gives the following linear matrix inequality (LMI): 
\begin{equation}
\begin{aligned}
    AQ+QA^\mathsf{T}
    +B_cL+L^\mathsf{T}B_c^\mathsf{T}
        &\prec0,\\
    QC^\mathsf{T}-B_cK_u&=B.
\end{aligned}
\label{eq:kyp_lmi}
\end{equation}

A strictly passive initial controller is obtained by solving
\begin{equation}
\begin{aligned}
\min_{Q,L,K_u}\quad &\sigma\\
\mathrm{s.t.}\quad
&AQ+QA^\mathsf{T}+B_cL+L^\mathsf{T}B_c^\mathsf{T}\preceq \sigma I_8,\\
&QC^\mathsf{T}-B_cK_u=B,\\
&\underline{q}I_8\preceq Q\preceq \bar{q}I_8,\\
&\|L\|_F,\ \|K_u\|_F\leq \bar{l}.
\end{aligned}
\label{eq:stage1}
\end{equation}
The above optimization can be solved by using the interior-point solver Clarabel, with user-defined bounds $\underline q=0.001$, $\bar q=10^4$, and $\bar l=50$.

The objective and first inequality minimize an upper bound on the eigenvalue of the congruence-transformed KYP matrix,
making the first condition in \eqref{eq:stage1} negative-definite. Then the second constraint is from the second condition in \eqref{eq:stage1}. The bounds $\underline q$ and $\bar q$ in the third constraint ensure positive definiteness and bound its condition number by $\frac{\bar{q}}{\underline{q}}$.
In the fourth constraint, $\|\cdot\|_F$ is the Frobenius norm. 
Thus, bounding $\|L\|_F$ and $\|K_u\|_F$ by $\bar l$ discourages excessively large entries in $L$ and $K_u$.

The first-stage solution establishes a feasible solution with a strict KYP passivity margin.
However, passivity alone does not guarantee small steady-state voltage deviations under load-current disturbances.
The closed-loop transfer matrix is $G(s)=C(sI_8-A_{\mathrm{cl}})^{-1} B_{\mathrm{cl}}$, so the DC gain is
\begin{equation}
G(0)=-CA_{\mathrm{cl}}^{-1}B_{\mathrm{cl}},
\label{eq:dc_gain}
\end{equation}
and this calls for stage 2 to minimize it.

\subsubsection{Stage 2} Fixing $Q$ and $K_u$ at their first-stage values, the second stage minimizes the closed-loop DC gain to reduce steady-state voltage deviations caused by the SEM:
\begin{equation}
\begin{aligned}
\min_L\quad&
\|CA_{\mathrm{cl}}^{-1}B_{\mathrm{cl}}\|_F^2 +\lambda\|L\|_F^2\\ \mathrm{s.t.}\quad&
A_{\mathrm{cl}}^\mathsf{T}P + PA_{\mathrm{cl}}\preceq-\mu I_8,
\end{aligned}
\label{eq:stage2}
\end{equation}
where $P=Q^{-1}$,
$A_{\mathrm{cl}}=A+B_cK_z=A+B_cLQ^{-1}$, $B_{\mathrm{cl}}=B+B_cK_u$,
and $\lambda,\mu>0$ are user-defined parameters.
The first objective term minimizes the closed-loop DC gain, reducing the steady-state terminal voltage deviation to constant input disturbances.
The regularization term $\lambda\|L\|_F^2$ discourages excessively large entries in $L$, while the constraint preserves a prescribed state-dissipation margin $\mu>0$.
The second condition in \eqref{eq:kyp_lmi} remains satisfied because $Q$ and $K_u$ are fixed at their first-stage values.

Although the Frobenius norm in objective function is an explicit expression, the dependence of $A_{\mathrm{cl}}^{-1}$ on $L$ makes the objective non-convex. Therefore, the second-stage problem is solved locally using sequential least-squares programming (SLSQP).

Since $\Delta x=Tz$ transforms only the state coordinates, the signal $u_c$ and its input-feedback gain $K_u$ remain unchanged, while the state-feedback gain is transformed by $K_x=K_zT^{-1}$.
The final controller is therefore implemented in physical coordinates as
\begin{equation}
u_c=K_x(x_F-x_E)+K_u(u-u_E).
\end{equation}
where $K_x=K_zT^{-1}=LQ^{-1}T^{-1}$.

\section{Case study}
\label{sec:case_study}

\begin{figure}[htbp]
    \centering
    \includegraphics[width=\linewidth]{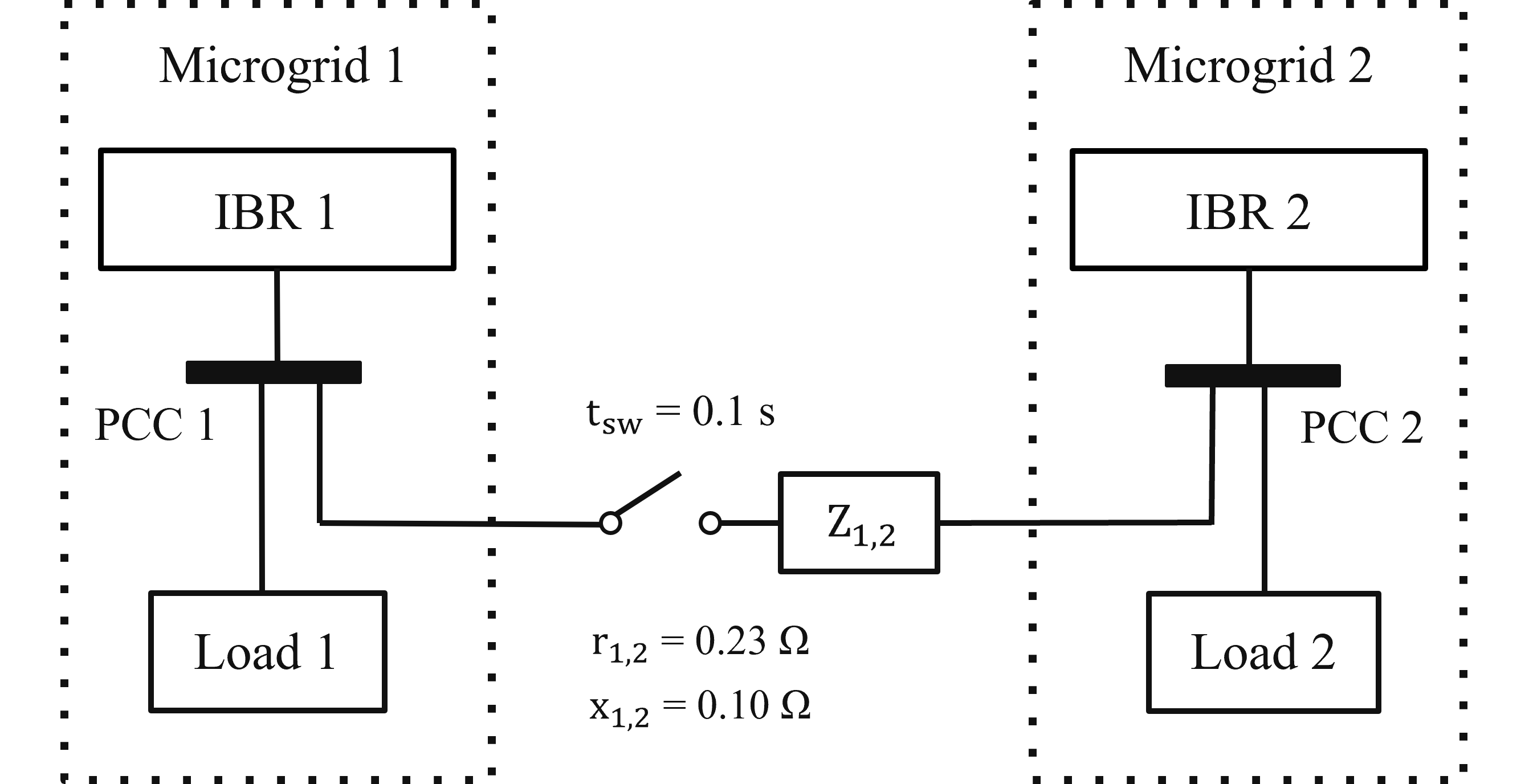}
    \caption{Two microgrids interconnected through a switched tie-line. }
    \label{fig400}
\end{figure}

This section evaluates the effectiveness of the proposed SEM through time-domain simulations of two networked microgrids in MATLAB Simulink. Fig.~\ref{fig400} illustrates the test system, in which each microgrid consists of one IBR and one constant-impedance load. Initially, the two microgrids operate independently. At $t=0.1$~s, the switch is closed, interconnecting the two microgrids through a tie-line with resistance $r_{1,2}=0.23~\Omega$ and reactance $x_{1,2}=0.10~\Omega$.

Two cases are considered here, namely the operation without and with the SEM deployed to IBR 2.

\subsection{Operation without the SEM}

\begin{figure}[htbp]
\centerline{\includegraphics[width=0.9\columnwidth]{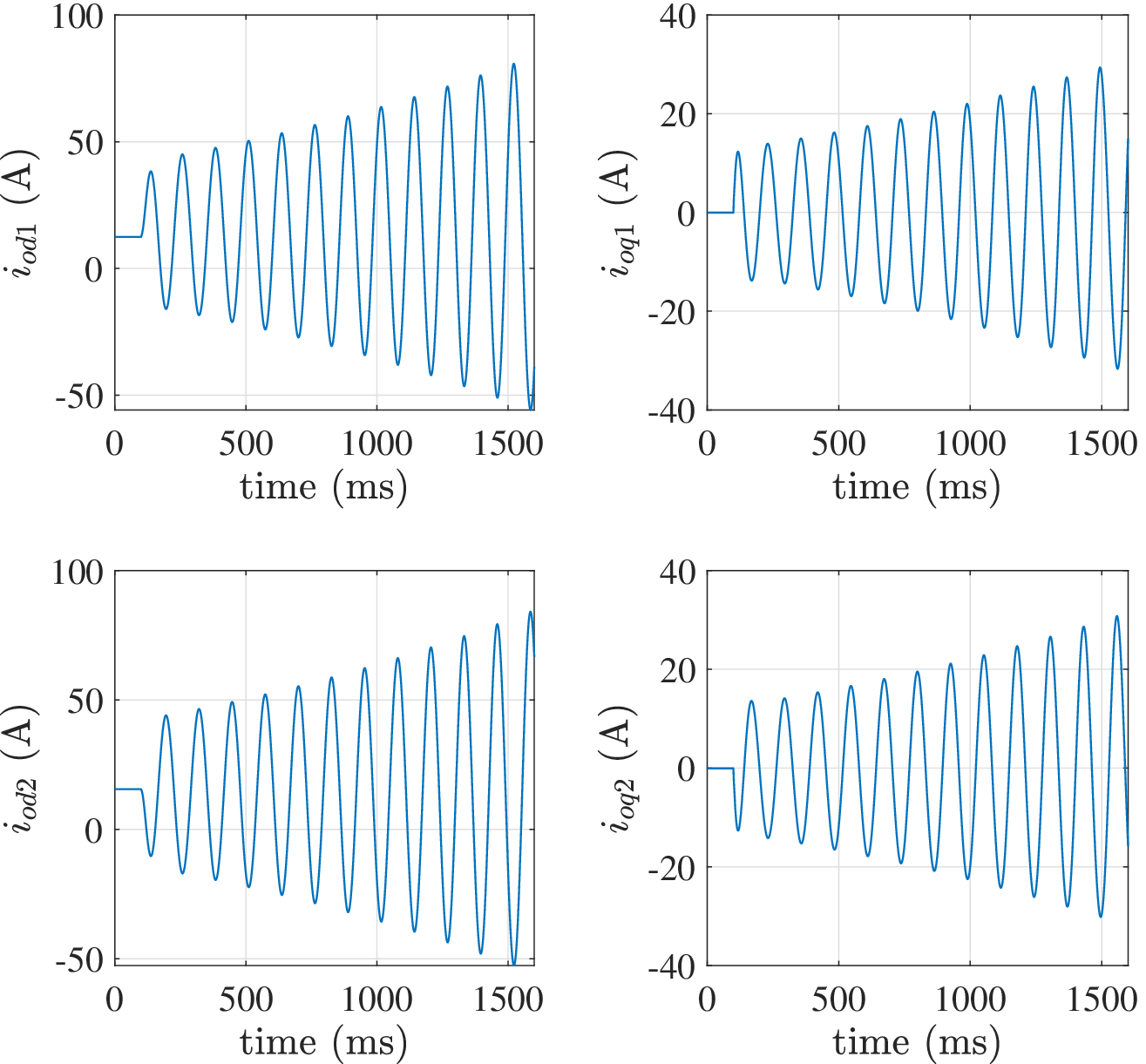}}
\caption{Terminal $dq$-axis currents of both IBRs without the SEM.}
\label{fig410}
\end{figure}

Fig.~\ref{fig410} presents the terminal currents the two IBRs without the SEM. Following the interconnection, the terminal currents at both IBRs exhibit growing oscillations. while the two microgrids are stable before interconnection.

\subsection{SEM Performance}

\begin{figure}[htbp]
\centerline{\includegraphics[width=0.9\columnwidth]{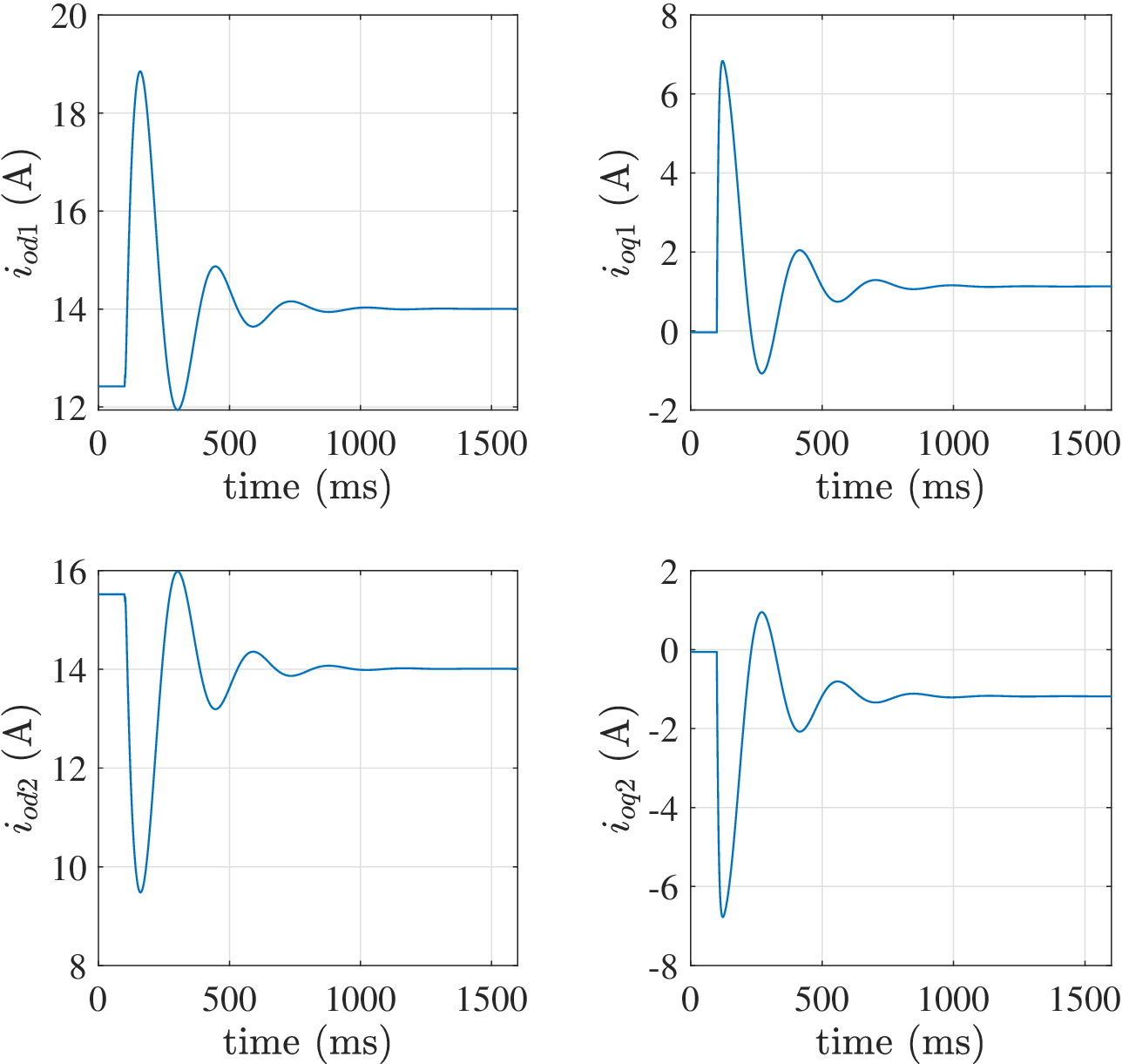}}
\caption{Terminal $dq$-axis currents of both IBRs with SEM introduced only to IBR 2.}
\label{fig420}
\end{figure}

\begin{figure}[htbp]
\centerline{\includegraphics[width=0.9\columnwidth]{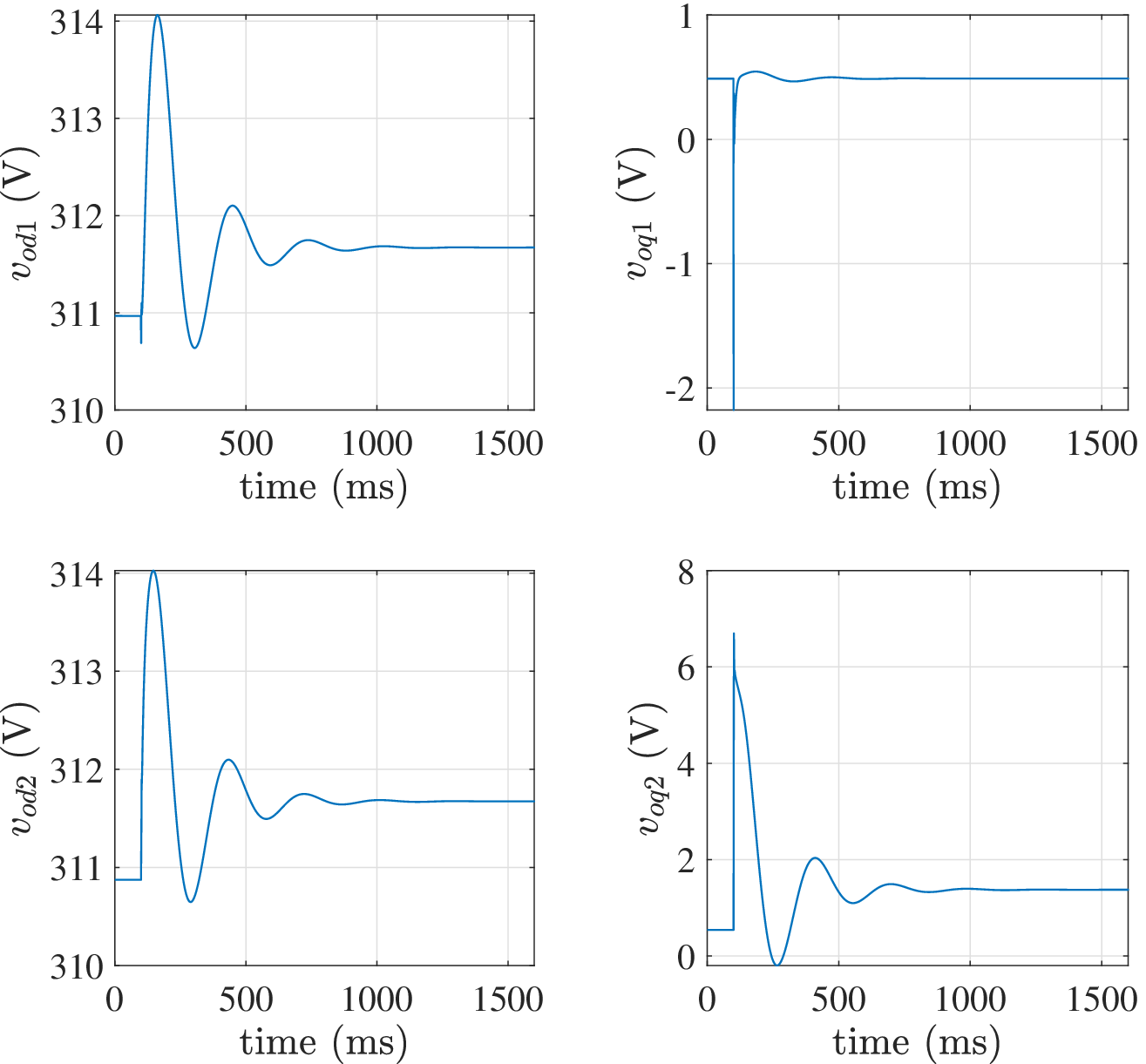}}
\caption{Terminal $dq$-axis voltages of both IBRs with SEM introduced only to IBR 2.}
\label{fig421}
\end{figure}

The proposed SEM is enabled in IBR 2, while all other components, parameters, and operating conditions of the two-IBR system remain unchanged.
Figs.~\ref{fig420} and \ref{fig421} illustrate the resulting terminal current and voltage responses of both IBRs, respectively. When the SEM is introduced, the instability shown in Fig. \ref{fig410} is mitigated. These results demonstrate the effectiveness of the proposed SEM in stabilizing the two networked microgrids, despite being applied only to IBR 2. It can be seen in Fig. \ref{fig421} that the $v_{od2}$ and $v_{oq2}$ in steady state are 311.674 V and 1.374 V, respectively. The deviation from the nominal voltage is only 0.677 V. Therefore, the voltage deviation introduced by the SEM is negligible.

\section{Conclusion}
\label{sec:concl}

This paper presents a stability enhancement module for GFM IBRs in microgrids. The proposed module is integrated into the existing IBR controller by modifying selected internal states rather than fully replacing it with a new controller.
The KYP lemma is used to formulate constraints on SEM parameters to ensure closed-loop system passivity.
This software module offers a decentralized implementation which requires only the local IBR dynamics and avoids any inter-IBR communication or knowledge of network dynamics.
Simulation results for a two-networked microgrid show that individually stable microgrids can exhibit instability after interconnection, and the proposed SEM mitigates the instability when implemented locally at the IBRs.
Future work will extend the SEM to microgrids containing both grid-forming and grid-following IBRs and conduct hardware-in-the-loop testing for real-time validation.

\bibliography{references}

\end{document}